\let\LetterKernelLabel\label
\documentclass[aps,prl,reprint,notitlepage,floatfix,superscriptaddress,
               longbibliography,amsmath,amssymb]{revtex4-2}

\ifdefined\IfFormatAtLeastTF
  \IfFormatAtLeastTF{2023-06-01}{\let\label\LetterKernelLabel}{}
\fi
\usepackage[utf8]{inputenc}
\usepackage{graphicx}
\usepackage{array}
\usepackage{amsmath,amsfonts,amssymb,amscd,mathtools}
\usepackage{amsthm}
\usepackage{braket}
\usepackage{microtype}
\usepackage{hyperref}
\usepackage[dvipsnames]{xcolor}
\definecolor{beamer@blendedblue}{rgb}{0.2,0.2,0.7}
\hypersetup{
  bookmarksnumbered=true,unicode=false,pdfstartview={FitH},
  pdftitle={Not All Bipartite Entangled States Are Useful for Classical Communication},
  pdfauthor={Kun Wang},pdfsubject={Classical capacity of standard quantum channels with a fixed shared state},
  colorlinks=true,linkcolor=beamer@blendedblue,citecolor=beamer@blendedblue,
  filecolor=beamer@blendedblue,urlcolor=beamer@blendedblue
}
\renewcommand{\baselinestretch}{1.1}
\usepackage{newtxtext,newtxmath}
\theoremstyle{plain}
\newtheorem{thm}{Theorem}
\newif\ifdraftmarks
\draftmarksfalse
\newcommand{\newresult}{\ifdraftmarks\textcolor{red}{\textbf{\upshape(New)}}~\fi}
\newcommand{\heading}[1]{\textbf{\textit{#1.}}---\ignorespaces}
\newcommand{\cN}{\mathcal{N}}
\newcommand{\cM}{\mathcal{M}}
\newcommand{\cK}{\mathcal{K}}
\newcommand{\cE}{\mathcal{E}}
\newcommand{\cT}{\mathcal{T}}
\newcommand{\cD}{\mathcal{D}}
\newcommand{\1}{\mathbb{I}}
\newcommand{\Ent}{H}
\newcommand{\MI}{I}
\newcommand{\Rel}{D}
\newcommand{\ketbra}[2]{\vert#1\rangle\!\langle#2\vert}
\newcommand{\dm}[1]{\ketbra{#1}{#1}}
\DeclareMathOperator{\tr}{Tr}
\DeclareMathOperator{\id}{id}
\DeclareMathOperator{\supp}{supp}
\DeclarePairedDelimiter\norm{\lVert}{\rVert}

\begin{document}

\title{Not All Bipartite Entangled States Are Useful for Classical Communication}
\author{Kun Wang}
\email{nju.wangkun@gmail.com}
\affiliation{\small College of Computer Science and Technology, National University of Defense Technology, Changsha 410073, China}
\date{\today}
\begin{abstract}
A singlet doubles a noiseless qubit channel's classical capacity. A long-standing question is whether every entangled state can raise some quantum channel's classical capacity. We prove that the answer is no in the standard model of one-way communication over memoryless channels. An equal mixture of a singlet and white noise is entangled and two-way distillable yet gives no gain. We determine the exact threshold for a gain, strictly above the entanglement threshold. Our one-copy entropy criterion shows how bound entanglement can raise an entanglement-breaking channel's capacity. Thus, neither two-way distillability nor a negative partial transpose is necessary or sufficient for a capacity gain.
\end{abstract}
\maketitle

\heading{Introduction}
Superdense coding, proposed in 1992~\cite{BennettWiesner1992} and demonstrated over fiber~\cite{WilliamsSadlierHumble2017}, doubles a noiseless qubit channel's classical capacity using one singlet. With unlimited entanglement, classical capacity~\cite{BSST1999,BSST2002} and classical simulation cost~\cite{BDHSW2014,BertaChristandlRenner2011} both equal the maximum quantum mutual information (see also Ref.~\cite{TakagiWangHayashi2020} for nonsignaling assistance). Limiting entanglement consumption~\cite{Shor2004} can induce superadditivity~\cite{ZhuZhuangShor2017}. With noisy assistance, the encoding matters. Capacity is additive under separable encoding~\cite{ZhuangZhuShor2017}. For a fixed shared state, the capacity admits a single-letter formula under product encoding~\cite{WangHayashi2021} and a regularized formula under unrestricted encoding~\cite{CaiWinter2024}. Dense coding gains depend on the state~\cite{Bowen2001,Hiroshima2001} and encoding~\cite{HorodeckiPiani2012,HayashiWang2022} and vanish for bound entanglement~\cite{HorodeckiDense2001}. Identifying useful states remains a focus of intense research.

More broadly, two decades of work have established the \emph{universal usefulness of entanglement} across quantum information, metrology, and thermodynamics. Every bipartite entangled state can enhance another state's teleportation power~\cite{Masanes2006} or reveal hidden nonlocality with an auxiliary state and local filtering~\cite{MasanesLiangDoherty2008}. In semiquantum games~\cite{Buscemi2012}, teleportation of quantum correlations~\cite{LipkaBartosikSkrzypczyk2020}, subchannel exclusion~\cite{DucuaraSkrzypczyk2020}, parameter estimation~\cite{TanNarasimhacharRegula2021}, and work extraction~\cite{HsiehGessner2026}, one can tailor the task to \emph{any} entangled state so that it outperforms \emph{every} separable state. Notably, every entangled state provides a single-copy discrimination advantage for two well-chosen channels~\cite{PianiWatrous2009}.

With memory and feedback, this advantage can increase classical capacity under product encoding~\cite{BaumlWinterYang2019}.
We call memoryless quantum channels without feedback \emph{standard}.
The theory of entanglement-assisted capacity~\cite{BSST1999,BSST2002} and its generalizations to
limited~\cite{Shor2004,ZhuZhuangShor2017} and noisy entanglement~\cite{ZhuangZhuShor2017} take a standard channel as given.
A complementary perspective fixes the shared state and varies the channel~\cite{Bauml2015}.
It is known that
some states useless for dense coding increase the capacity of standard channels~\cite{BaumlWinterYang2019}.
\emph{Can every bipartite entangled state increase the classical capacity of some standard quantum channel?}
A positive answer would extend universal usefulness to classical communication and give quantum Shannon theory a new operational characterization of entanglement.

\begin{figure}[t]
\centering
\includegraphics[width=\columnwidth]{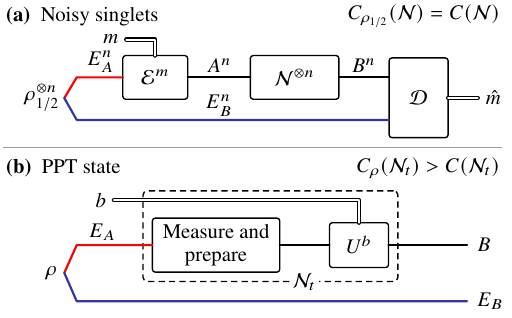}
\caption{%
\textbf{Classical communication assisted by a fixed state.} 
(a) For the equal mixture $\rho_{1/2}$ of a singlet and white noise, even a joint encoder $\cE^m$ gives no capacity gain. 
(b) The fixed entanglement-breaking channel $\cN_t$ (dashed box) takes a bit $b$ (double line) and Alice's share $E_A$ of a state with positive partial transpose (PPT). The bit controls the phase flip $U^b$. Bob decodes jointly on the pairs $BE_B$. For sufficiently small $t>0$, the code beats the unassisted capacity.}
\label{fig:protocols}
\end{figure}

We disprove this conjecture. A two-way distillable noisy singlet helps distinguish channels yet gives no gain on \emph{any} standard channel, even with joint encoding of arbitrarily many copies. We find the exact noise tolerance of a useful singlet. Our one-copy criterion shows how bound entanglement, although undistillable~\cite{HorodeckiBound1998}, can raise the capacity of an entanglement-breaking channel (Figure~\ref{fig:protocols}).

\heading{Communication assisted by a fixed state}
For $n$ uses of a standard quantum channel $\cN_{A\to B}$, Alice and Bob share $n$ copies of a fixed state $\rho_{E_AE_B}$~\cite{WangHayashi2021,CaiWinter2024}.
Alice must send even classical messages through $\cN$. Bob cannot reply.
To send a uniformly chosen message $m\in\{1,\ldots,M_n\}$, Alice applies a joint encoding channel $\cE^m:E_A^n\to A^n$.
Bob receives
\begin{align}
 \omega_m&\coloneqq \left[(\cN^{\otimes n}\circ\cE^m)\otimes\id_{E_B^n}\right](\rho^{\otimes n})
 \label{eq:codeword}
\end{align}
and estimates $m$ by a joint decoding measurement $\cD \coloneqq \{D_m\}$ on $B^nE_B^n$. Figure~\ref{fig:protocols}(a) illustrates this protocol. The average error is $1-M_n^{-1}\sum_m\tr(D_m\omega_m)$. The assisted capacity $C_\rho(\cN)$ is the supremum of rates $\liminf_{n\to\infty} n^{-1}\log_2 M_n$ achievable with vanishing average error. All systems are finite dimensional. We measure entropies in bits and rates in bits per use.

Write $\Ent$ for the von Neumann entropy~\cite{Wilde2017}. For a channel $\cK$, the Holevo quantity $\chi(\cK)$ is the maximum of $\Ent(\sum_m p_m\sigma_m)-\sum_m p_m\Ent(\sigma_m)$ over its output ensembles $\{p_m,\sigma_m\}$. The unassisted capacity is~\cite{Holevo1998,SchumacherWestmoreland1997}
\begin{align}
 C(\cN)&=\sup_{n\ge1}\frac{1}{n}\chi(\cN^{\otimes n}).
 \label{eq:benchmark}
\end{align}
Inputs may be entangled across uses. Alice can ignore her share, so $C_\rho(\cN)\ge C(\cN)$. 
We call $\rho$ \emph{useful} if the inequality is strict for some standard channel $\cN$. The channel may be tailored to $\rho$.
Separable states cannot help~\cite{BaumlWinterYang2019}.

\heading{A distillable state that never helps}
One might first distill singlets for dense coding. A state is \emph{two-way distillable} if local operations and free classical communication in both directions yield singlets at a positive asymptotic rate~\cite{BDSW1996}. This definition allows Bob to tell Alice which pairs to keep. In Eq.~\eqref{eq:codeword}, Alice must encode without such feedback. Does two-way distillability nevertheless guarantee a capacity gain?

Consider the two-qubit Werner states with singlet weight $p$,
\begin{align}
 \rho_p&\coloneqq p\,\dm{\psi^-}+(1-p)\1/4,\qquad 0\le p\le1,
 \label{eq:werner}
\end{align}
where $\ket{\psi^-} \coloneqq (\ket{01}-\ket{10})/\sqrt2$. The least eigenvalue of the partial transpose $\rho_p^{T_{E_B}}$ is $(1-3p)/4$, hence $-1/8$ at $p=1/2$. Thus $\rho_{1/2}$ is entangled~\cite{HorodeckiPPT1996}. It is distillable with two-way classical communication~\cite{HorodeckiDistill1997} but not with one-way communication~\cite{BDSW1996}. Yet it never helps.

\begin{thm}\label{thm:no}\newresult
For every standard quantum channel $\cN$,
\begin{align}
 C_{\rho_{1/2}}(\cN)=C(\cN).
 \label{eq:no}
\end{align}
The equality holds for any finite number of independent copies of $\rho_{1/2}$ at each blocklength.
\end{thm}

The failure of one-way distillation alone cannot explain this equality. For example, $\rho_{3/5}$ is also one-way undistillable, yet direct encoding with this state increases the capacity of a suitable channel~\cite{BaumlWinterYang2019}.
To prove Theorem~\ref{thm:no}, we fix an arbitrary joint encoder and replace the pairs one by one with locally prepared signals without reducing the Holevo information.
For one pair and any test channel $\cM:E_A\to B$, let $\omega \coloneqq (\cM\otimes\id_{E_B})(\rho_{1/2})$. Bob's conditional entropy is $\Ent(B|E_B) \coloneqq \Ent(BE_B)-\Ent(E_B)$. To probe the three Pauli components of the singlet correlations, we use both eigenstates of each Pauli matrix. Sampling these six signals $\tau_1,\ldots,\tau_6$ uniformly preserves the mean output $\nu \coloneqq \cM(\1/2)$. Appendix~\ref{app:six} proves
\begin{align}
 \Ent(B|E_B)_\omega&\ge
 \tfrac16\sum_{j=1}^6\Ent(\cM(\tau_j)).
 \label{eq:six}
\end{align}
Subtracting both sides from $\Ent(\nu)$ shows that the Holevo information of the six signals is at least $\MI(B{:}E_B)_\omega$.

The three components are orthogonal in the quadratic form of Appendix~\ref{app:six}. In nats, the mutual information is at most $(1-\ln2)/2$ times the sum of their squared lengths, whereas the Holevo information is at least $1/6$ times that sum.

\textit{Replacing one pair at a time.}
Since Eq.~\eqref{eq:six} holds for \emph{every} test channel, the test can include the joint encoder, the physical channel and all remaining pairs.
For general $\rho$, each replacement may cost information. To bound the total loss, allow $\epsilon\ge0$ bits per pair. Suppose every test admits an ensemble $\{q_j,\tau_j\}$ of mean $\alpha \coloneqq \rho_{E_A}$ satisfying
\begin{align}
 \Ent(B|E_B)_{(\cM\otimes\id)(\rho)}
 &\ge\sum_j q_j\Ent(\cM(\tau_j))-\epsilon .
 \label{eq:replace}
\end{align}

Fix a message and combine its encoder on $k$ pairs with a block channel $\cK$ into $\cT:E_A^k\to Y$. To test the first pair while retaining Bob's other $k-1$ shares $R$, set
\begin{align}
 \cM(T)&\coloneqq (\cT\otimes\id_R)(T\otimes\rho^{\otimes(k-1)}).
 \label{eq:append}
\end{align}
Since $E_{B,1}$ and $R$ remain independent, the left side of Eq.~\eqref{eq:replace} becomes
\begin{align}
 \Ent(YR|E_{B,1})&=\Ent(R)+\Ent(Y|E_B^k).
 \label{eq:peel}
\end{align}
Every replacement preserves the marginal on $R$.
Subtracting $\Ent(R)$ leaves $\Ent(Y|R)$ in each branch, the conditional entropy needed for the next replacement.
In branch $j$ we repeat with $T\mapsto\cT(\tau_j\otimes T)$. Each conditional ensemble has mean $\alpha$, so after $k$ steps the product signals $\{q_z,\tau_z\}$ have mean $\alpha^{\otimes k}$ and satisfy
\begin{align}
 \Ent(Y|E_B^k)_{(\cT\otimes\id)(\rho^{\otimes k})}
 &\ge\sum_z q_z\Ent(\cT(\tau_z))-k\epsilon .
 \label{eq:many}
\end{align}

Now let $M$ label messages $m$ with probabilities $p_m$ and assisted outputs $\omega_m$ on $YE_B^k$. Independence of $M$ and $E_B^k$ gives
\begin{align}
 \MI(M{:}YE_B^k)&=\MI(ME_B^k{:}Y)-\MI(E_B^k{:}Y),\label{eq:chain}\\
 \MI(ME_B^k{:}Y)&=\Ent(Y)-\sum_m p_m\Ent(Y|E_B^k)_{\omega_m}.
 \label{eq:message}
\end{align}
For each $m$, Alice applies the original encoder to the replacement signals. Their mean $\alpha^{\otimes k}$ preserves $\Ent(Y)$. The labels $(m,z)$ index a candidate ensemble for $\chi(\cK)$, so Bob need never decode $z$. By Eqs.~\eqref{eq:many} and~\eqref{eq:message} this ensemble has Holevo information at least $\MI(ME_B^k{:}Y)-k\epsilon$. Equation~\eqref{eq:chain} gives
\begin{align}
 \MI(M{:}YE_B^k)&\le\chi(\cK)+k\epsilon .
 \label{eq:bound}
\end{align}
For $\rho_{1/2}$, Eq.~\eqref{eq:six} gives $\epsilon=0$ regardless of $k$. With $\cK=\cN^{\otimes n}$, Fano's inequality and Eq.~\eqref{eq:benchmark} bound the rate by $C(\cN)$. Ignoring the pairs attains it, proving Theorem~\ref{thm:no}. Appendix~\ref{app:six} extends the counterexample to every local dimension $d\ge3$.

\heading{A one-copy characterization of usefulness}
By Eq.~\eqref{eq:bound}, lossless replacements ($\epsilon=0$) rule out a gain.
Even if we allow the ensemble mean to differ from $\alpha$, a lossless replacement in Eq.~\eqref{eq:replace} requires $\Ent(B|E_B)\ge\Ent_{\min}(\cM)$, since every output entropy is at least $\Ent_{\min}(\cM) \coloneqq \min_\tau\Ent(\cM(\tau))$.
Ref.~\cite{BaumlWinterYang2019} suggested minimizing $\Delta S\coloneqq\Ent(B|E_B)-\Ent_{\min}(\cM)$ over channels.
We call $-\Delta S$ the \emph{entropy deficit} and take its supremum over all tests with finite output dimension,
\begin{align}
 G(\rho)&\coloneqq \sup_{\cM}\left[
 \Ent_{\min}(\cM)-\Ent(B|E_B)_{(\cM\otimes\id)(\rho)}\right].
 \label{eq:G}
\end{align}
A constant test gives $G(\rho)\ge0$. Since $\Ent_{\min}(\cM)\le\Ent(\cM(\alpha))$, data processing gives $G(\rho)\le\MI(E_A{:}E_B)_\rho$.

Write $\chi_\rho(\cK)$ for the maximum one-use Holevo information with one copy of $\rho$. From a test $\cM$ with positive deficit, Ref.~\cite{BaumlWinterYang2019} constructs a channel $\cK$ with $\chi_\rho(\cK)>\chi(\cK)$. For entanglement-breaking $\cM$, additivity guarantees a capacity gain.
By adding flagged erasures to $\cK$, we obtain a capacity gain even when $\cM$ is not entanglement breaking. Conversely, a gain requires a positive deficit for some test.

\begin{thm}\label{thm:criterion}\newresult
A state $\rho$ is useful if and only if $G(\rho)>0$. More precisely,
\begin{align}
 G(\rho)&=\sup_{\cK}\,[\chi_\rho(\cK)-\chi(\cK)],\label{eq:gain}\\
 C_\rho(\cN)&\le C(\cN)+G(\rho)\quad\text{for all }\cN.
 \label{eq:capbound}
\end{align}
Whenever $\rho$ is useful, encoding separately on each copy suffices for a strict gain on some standard channel.
\end{thm}

\textit{Converse.} A minimizing input need not equal $\alpha$. We show that imposing this mean still permits $\epsilon=G(\rho)$ in Eq.~\eqref{eq:replace}.
Suppose a test $\cM$ violates this claim. We will use it to construct another test whose deficit exceeds the supremum in Eq.~\eqref{eq:G}.
Put $s_0 \coloneqq \Ent(B|E_B)_{(\cM\otimes\id)(\rho)}$. The attainable pairs of means and average output entropies form the compact convex hull of the graph of $\tau\mapsto\Ent(\cM(\tau))$. The point $(\alpha,s_0+G(\rho))$ lies strictly below this hull. Since the hull contains a point directly above it, a strictly separating hyperplane is the graph of an affine function. Unit trace lets us write this function as $\tr(K\tau)$ for some Hermitian $K$. Thus
\begin{align}
 \Ent(\cM(\tau))&\ge\tr(K\tau)\quad\text{for all }\tau,\label{eq:support}\\
 \tr(K\alpha)-s_0&>G(\rho).
 \label{eq:delta}
\end{align}

Equation~\eqref{eq:delta} gives a gap at $\alpha$, but the minimum output entropy in Eq.~\eqref{eq:G} may occur elsewhere. To make the lower bound in Eq.~\eqref{eq:support} independent of $\tau$, we add random bits whose entropy cancels $\tr(K\tau)$, adapting Shor's channel extension~\cite{ShorEquivalence2004}. Choose $c>\lambda_{\max}(K)$, set $D \coloneqq c\1-K$ and $d_K \coloneqq \norm{D}_\infty$. For an integer $L>0$, let $\cM_L$ apply $\cM$ with probability $w \coloneqq L/(L+d_K)$. Otherwise it measures the effect $D/d_K$, reports the binary outcome and appends $L$ independent fair bits on success. A flag in $B'$ identifies the branch.

Since $(1-w)L/d_K=w$, the bits contribute $w[c-\tr(K\tau)]$. Together with $w\Ent(\cM(\tau))$ this gives at least $wc$. With assistance, the sum becomes $ws_0+w[c-\tr(K\alpha)]=w(c-\delta)$, where $\delta\coloneqq\tr(K\alpha)-s_0$. The binary outcome contributes at most one bit on its branch. Writing $h_2$ for binary entropy gives
\begin{align}
 \Ent_{\min}(\cM_L)&\ge h_2(w)+wc, \label{eq:flagmin}\\
 \Ent(B'|E_B)&\le h_2(w)+w(c-\delta)+1-w .
 \label{eq:flagcond}
\end{align}
The deficit is thus at least $w\delta-(1-w)$. As $L\to\infty$, this bound tends to $\delta>G(\rho)$ by Eq.~\eqref{eq:delta}, contradicting Eq.~\eqref{eq:G} for large finite $L$. With $k=1$, Eq.~\eqref{eq:bound} bounds the Holevo gain in Eq.~\eqref{eq:gain}. With $k=n$ it yields Eq.~\eqref{eq:capbound} by the argument of Theorem~\ref{thm:no}.

\textit{Achievability.} To convert the deficit into a Holevo gain, we give both codes the same mean output on $B$ so its entropy cancels. Let $\cK$ apply a Weyl unitary selected by a classical input to the output of $\cM$~\cite{BaumlWinterYang2019}. Uniform rotations give mean $\1_B/\dim B$ while preserving each letter's entropy. A minimizing input thus attains $\chi(\cK)=\log_2\dim B-\Ent_{\min}(\cM)$ since mixing cannot lower the minimum entropy. With Alice's share, the mean is $(\1_B/\dim B)\otimes\rho_{E_B}$. Subtracting $\chi(\cK)$ from the achieved Holevo information leaves precisely the deficit in Eq.~\eqref{eq:G}. Taking the supremum proves Eq.~\eqref{eq:gain}.

A gain over $\chi(\cK)$ may still fall short of $C(\cK)$. To suppress the benefit of joint inputs, let $\cN_u$ transmit the output of $\cK$ with probability $u$ and otherwise report an erasure. Erasures carry no information, so $\chi_\rho(\cN_u)=u\chi_\rho(\cK)$. The heralded channel bound~\cite{GaoJungeLaRacuente2018} gives
\begin{align}
 \lim_{u\to0} C(\cN_u)/u=\chi(\cK).
 \label{eq:herald}
\end{align}
Regularization contributes only $o(u)$, whereas the assisted Holevo gain is linear in $u$. Thus $\chi_\rho(\cN_u)>C(\cN_u)$ for sufficiently small fixed $u>0$. Independent letters achieve this rate~\cite{Holevo1998,SchumacherWestmoreland1997}.

\heading{The exact threshold for noisy singlets}
When does $\rho_p$ become useful?
The depolarizing test $\cM_-(T)\coloneqq(2\tr(T)\1-T)/3$~\cite{BaumlWinterYang2019} has minimum output entropy $h_2(1/3)$, attained on every pure input.
Its joint output on $\rho_p$ has spectrum $\lambda(p)$ with eigenvalues $(1-p)/4$ and $(3+p)/12$, the latter threefold. Its entropy deficit is
\begin{align}
 \delta_-(p)&\coloneqq 1+h_2(1/3)-\Ent(\lambda(p))\le G(\rho_p).
 \label{eq:wernergap}
\end{align}
The deficit increases strictly through its unique zero $p_*$. Above $p_*$ this test certifies a gain by Theorem~\ref{thm:criterion}.
Can any test succeed at or below $p_*$?

\begin{figure}[!tbp]
\centering
\includegraphics[width=\columnwidth]{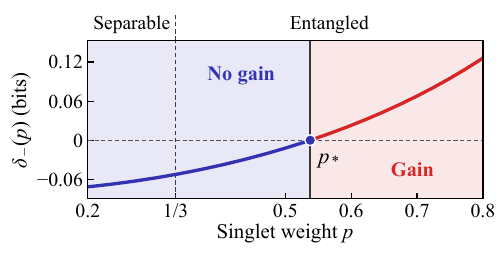}
\caption{%
\textbf{Exact threshold for noisy singlets.}
Entanglement begins above $1/3$. A capacity gain is possible exactly where the depolarizing test~\cite{BaumlWinterYang2019} has positive deficit $\delta_-(p)$.
The filled point at $p_*$ belongs to the no-gain region.}
\label{fig:window}
\end{figure}

Appendix~\ref{app:threshold} extends the six-signal comparison~\eqref{eq:six} to every $p\le p_*$ and every test, regardless of its output dimension. Hence $G(\rho_p)=0$ throughout this range and
\begin{align}
 \rho_p\text{ is useful}\quad&\Longleftrightarrow\quad p>p_*,
 \qquad p_*\simeq0.537673 .
 \label{eq:window}
\end{align}
Throughout $1/3<p\le p_*$, the pair is entangled and two-way distillable~\cite{HorodeckiDistill1997}, yet it cannot increase any standard channel's capacity (Figure~\ref{fig:window}).

\heading{How bound entanglement helps}
To test whether two-way distillability is necessary, we turn to states with positive partial transpose (PPT), which are undistillable even with two-way communication~\cite{HorodeckiBound1998}.
Local channels preserve PPT on any number of copies.
Every PPT output satisfies $\omega_{BE_B}\le\1_B\otimes\omega_{E_B}$ since the reduction map $T\mapsto\tr(T)\1-T$ is a transpose followed by a completely positive map with Choi matrix equal to identity minus swap. Operator monotonicity of the logarithm gives $\Ent(B|E_B)_\omega\ge0$, ruling out a dense coding gain over a noiseless channel~\cite{HorodeckiDense2001}.

A noisy test can have positive minimum output entropy. By Theorem~\ref{thm:criterion}, a PPT state can therefore help if
\begin{align}
 0\le\Ent(B|E_B)_{(\cM\otimes\id)(\rho)}<\Ent_{\min}(\cM).
 \label{eq:ppttest}
\end{align}

\begin{thm}\label{thm:ppt}\newresult
There exist a fixed entangled state $\rho$ on $\mathbb C^4\otimes\mathbb C^6$ with $\rho^{T_{E_B}}=\rho$ and a family of entanglement-breaking channels $\cN_t$ from dimension eight to six such that, for all sufficiently small $t>0$,
\begin{align}
 C_\rho(\cN_t)\ge\chi_\rho(\cN_t)>C(\cN_t).
 \label{eq:pptgain}
\end{align}
\end{thm}

We encode a bit in the signs of five coherences [Figure~\ref{fig:protocols}(b)]. Their amplitudes are scalars without assistance and matrices when Bob retains his share. Larger coherences can lower the letter entropy while a uniform bit keeps the mean output fixed.

\textit{Scalar and matrix bounds.}
Choose five Hermitian observables $F \coloneqq (F_1,\ldots,F_5)$ on $E_A$ satisfying
\begin{align}
 \sum_{j=1}^5[\tr(F_j\tau)]^2\le1\quad\text{for every state }\tau.
 \label{eq:unitball}
\end{align}
For a shared state $\rho$, the amplitudes involve $X_j \coloneqq \tr_{E_A}[(F_j\otimes\1)\rho]$. Write $\beta \coloneqq \rho_{E_B}$. The coherences couple a large block proportional to $\beta$ to five small blocks. The Schur complement thus weights the squared amplitudes by $\beta^{-1}$ on its support. 
To exceed the scalar bound we seek a PPT state with
\begin{align}
 Q_F(\rho) \coloneqq \sum_{j=1}^5\tr(X_j\beta^{-1}X_j)>1.
 \label{eq:q}
\end{align}
For $\tau\otimes\beta$, $X_j=\tr(F_j\tau)\beta$, so $Q_F$ reduces to the sum in Eq.~\eqref{eq:unitball}. Convexity extends the bound to separable states. For Hermitian $X$ supported on $\supp\beta$, completing the square gives
\begin{align}
 \tr(X\beta^{-1}X)=\max_D\left[2\operatorname{Re}\tr(D^\dagger X)-\tr(D^\dagger\beta D)\right].
 \label{eq:convex}
\end{align}
The maximizer is $D=\beta^{-1}X$. Thus each term in $Q_F$ is a maximum of linear functions of $\rho$.

\textit{Turning the excess into a rate.}
The orthonormal basis of $B$ consists of a common reference vector $\ket0$ and one vector $\ket j$ for each observable $F_j$, giving $\dim B=1+5=6$. For $0<t<1$, the channel $\cM_t$ measures the ten effects $(\1\pm F_j)/10$ and, on outcome $(j,\pm)$, prepares
\begin{align}
 \ket{\psi_{j,\pm}} \coloneqq \sqrt{1-t}\ket0\pm\sqrt t\ket j,
 \quad 1\le j\le5 .
 \label{eq:signals}
\end{align}
Equation~\eqref{eq:unitball} ensures positivity of the effects. To encode $b$, Alice supplies a qubit in state $\ket b$ together with her four-dimensional share $E_A$, so $\dim A=2\times4=8$. The fixed channel $\cN_t$ reads $b$ by measuring the qubit in the computational basis. It applies $\cM_t$ to $E_A$ followed by $U^b$ on $B$, where $U \coloneqq \dm0\oplus(-\1_5)$. Both channels break entanglement.

The bit flips all five coherences between $\ket0$ and $\ket j$. In units of $\sqrt{t(1-t)}/5$, their amplitudes are $\tr(F_j\tau)$ for input $\tau$ and $X_j$ for $\rho$.
A uniform bit cancels them, giving means $\mu_t \coloneqq (1-t)\dm0\oplus t\1_5/5$ and $\mu_t\otimes\beta$, respectively.
Every unassisted output dephases to $\mu_t$ and is a mixture of sign rotations of outputs of $\cM_t$. Thus a minimizing input and a uniform bit maximize the mean entropy and minimize the letter entropy. Additivity for entanglement-breaking channels~\cite{Shor2002} gives the capacity. With $\omega_t \coloneqq (\cM_t\otimes\id)(\rho)$,
\begin{align}
 C(\cN_t)&=\Ent(\mu_t)-\Ent_{\min}(\cM_t),\label{eq:exactC}\\
 \chi_\rho(\cN_t)&\ge\Ent(\mu_t)-\Ent(B|E_B)_{\omega_t}.
 \label{eq:sign}
\end{align}
The gain is therefore at least the entropy deficit in Eq.~\eqref{eq:ppttest}.

As $t\to0$, the small eigenvalues govern the leading entropy contribution.
The Schur complement of the $\ket0$ block controls their total weight [Eq.~\eqref{eq:matrix}]. Its trace is $t[1-Q_F(\rho)/25]$ with assistance and at least $24t/25$ without it by Eq.~\eqref{eq:unitball}.
With $L_t \coloneqq t\log_2(1/t)$, Appendix~\ref{app:ppt} gives
\begin{align}
 C(\cN_t)&\le L_t/25+O(t),\label{eq:asymC}\\
 \chi_\rho(\cN_t)&\ge Q_F(\rho)L_t/25-O_\rho(t).
 \label{eq:asymA}
\end{align}
Since $L_t/t$ diverges, any $Q_F(\rho)>1$ guarantees a gain for sufficiently small $t$.

\textit{Finding a PPT state.}
One polynomial will enforce Eq.~\eqref{eq:unitball} and yield the violation in Eq.~\eqref{eq:q}.
Let $x \coloneqq (a,b,c,z)^{\mathsf T}\in\mathbb R^4$ and $s \coloneqq x^{\mathsf T}x$.
Choose real symmetric $F_j$ so that $q_j \coloneqq x^{\mathsf T}F_jx$ satisfy $\sum_j q_j^2=s^2-f$ (Appendix~\ref{app:ppt}), where $f$ is the scaled Choi--Lam quartic~\cite{ChoiLam1977}
\begin{align}
 f \coloneqq a^2b^2+b^2c^2+c^2a^2+(z/5)^4-4abcz/5 .
 \label{eq:cl}
\end{align}
The arithmetic--geometric mean inequality gives $f\ge0$, proving Eq.~\eqref{eq:unitball} for real unit vectors. For complex inputs only the real part of the density matrix contributes, so the bound follows by spectral decomposition and convexity.

Averaging product projectors would give a separable state. For a product vector $x\otimes y$ with $y$ quadratic, positivity on squares of cubics already suffices to obtain a positive operator. This permits a linear functional $\ell$ on homogeneous sextics with $\ell(h^2)\ge0$ for every real homogeneous cubic $h$ but $\ell(sf)=-15$ despite $sf\ge0$ (Appendix~\ref{app:ppt}). Choose $\eta \coloneqq 1/100$ to limit the normalization cost and $y \coloneqq (s,\eta q_1,\ldots,\eta q_5)^{\mathsf T}$ to cancel $\beta^{-1}$. Applying $\ell$ entrywise, define
\begin{align}
 \rho \coloneqq Z^{-1}\ell[xx^{\mathsf T}\otimes yy^{\mathsf T}],\quad
 Z \coloneqq \ell(s\,y^{\mathsf T}y).
 \label{eq:pptstate}
\end{align}
For real $v$, $Z v^{\mathsf T}\rho v=\ell([v^{\mathsf T}(x\otimes y)]^2)\ge0$. Symmetry of $yy^{\mathsf T}$ gives $\rho^{T_{E_B}}=\rho$.

Since $Z\beta=\ell(syy^{\mathsf T})$ and $ZX_j=\ell(q_jyy^{\mathsf T})$, the identity $q_j y_0=sy_j/\eta$ gives $X_j\ket0=\beta\ket j/\eta$. Thus $\beta^{-1}$ cancels in the zeroth diagonal entry of each positive term in Eq.~\eqref{eq:q}. Keeping these entries gives
\begin{align}
 Q_F(\rho)&\ge\frac{\sum_j\ell(sq_j^2)}{Z}
 =\frac{52323}{52308+52323/10^4}>1 .
 \label{eq:qbound}
\end{align}
Here $\sum_j\ell(sq_j^2)=\ell(s^3)-\ell(sf)$. The excess $-\ell(sf)=15$ outweighs the normalization cost $52323\eta^2$, proving Theorem~\ref{thm:ppt}.

\textit{Size of the advantage.}
To compare rates by their ratio, first note that $C(\cN_t)>0$. The input $x=(1,0,0,0)^{\mathsf T}$ gives $q_1=1$, so the two signs yield distinct outputs. Equations~\eqref{eq:asymC} and~\eqref{eq:asymA} imply
\begin{align}
 \liminf_{t\to0}\frac{C_\rho(\cN_t)}{C(\cN_t)}
 \ge Q_F(\rho)>1+\frac{1}{6000}.
 \label{eq:relative}
\end{align}
Both rates vanish as $t\to0$. Entanglement breaking makes each $\omega_m$ separable across $B^n{:}E_B^n$, so $\Ent(B^n|E_B^n)_{\omega_m}\ge0$ in Eq.~\eqref{eq:message}. Each output marginal dephases to $\mu_t$, so subadditivity gives $C_\rho(\cN_t)\le\Ent(\mu_t)$. For $0<t\le2^{-16\,384}$ the sign code gains over $0.007t$ bits per use. Direct spectral evaluation gives about $0.00908t$ at the endpoint (Appendix~\ref{app:ppt}).

\heading{Conclusions}
We have shown that universal usefulness in channel discrimination~\cite{PianiWatrous2009} 
does not extend to the standard model of one-way classical communication over memoryless channels.
A state $\rho$ increases the classical capacity on some standard channel if and only if 
its one-copy entropy deficit $G(\rho)$ is positive (Theorem~\ref{thm:criterion}).
The state $\rho_{1/2}$ has a negative partial transpose (NPT) and is two-way
distillable~\cite{BDSW1996,HorodeckiDistill1997}, yet it never raises classical capacity (Theorem~\ref{thm:no}).
The PPT state in Theorem~\ref{thm:ppt} is undistillable~\cite{HorodeckiBound1998} 
yet raises the classical capacity of an entanglement-breaking channel.
Thus neither two-way distillability nor NPT entanglement is necessary or sufficient for a capacity gain.

A noisy singlet is useful exactly when its white-noise fraction is below $1-p_*\simeq46.23\%$ (Figure~\ref{fig:window}).
Our PPT construction uses local dimensions four and six. It remains open whether a PPT entangled state of 
two qutrits can increase the capacity of some standard channel. 
This is the smallest system with equal local dimensions admitting PPT entanglement~\cite{HorodeckiPPT1996}.

\heading{Acknowledgments}
K.W. acknowledges support from the National Natural Science Foundation of China (Grant No. 12504584).
OpenAI's ChatGPT assisted with proof exploration, numerical simulation, figures and writing.
The author takes full responsibility for the results.

%

\appendix
\onecolumngrid
\clearpage
\renewcommand{\baselinestretch}{1}
\fontsize{9}{10.5}\selectfont
\setlength{\abovedisplayskip}{3pt plus 1pt minus 1pt}
\setlength{\belowdisplayskip}{\abovedisplayskip}
\setlength{\abovedisplayshortskip}{0pt plus 1pt}
\setlength{\belowdisplayshortskip}{\belowdisplayskip}
\setlength{\jot}{2pt}
\section{The six Pauli states suffice}\label{app:six}

To prove Eq.~\eqref{eq:six}, we compare the mutual information of the noisy pair with the Holevo information of the six Pauli signals. We bound both in terms of the same quadratic form. A unitary on $E_B$ changes the singlet to $\ket{\Phi} \coloneqq (\ket{00}+\ket{11})/\sqrt2$ without changing any conditional entropy. Put $\pi \coloneqq \1/2$, $\sigma \coloneqq (\cM\otimes\id)(\dm{\Phi})$, $\nu \coloneqq \cM(\pi)$, $\xi \coloneqq \nu\otimes\pi$, and $\Delta \coloneqq \sigma-\xi$. Every output of $\cM$ is supported on $\supp\nu$ since each input is bounded by $2\pi$. Work on that support. The output for singlet weight $p$ is $\xi+p\Delta$, with mutual information $\Rel(\xi+p\Delta\Vert\xi)$, where $\Rel$ denotes quantum relative entropy.

The quadratic form arises from the second derivative of relative entropy. For a traceless Hermitian $A$, integrating twice in natural units gives~\cite{BelzigGaoSmithWu2025}
\begin{align}
 (\ln 2)\Rel(\xi+uA\Vert\xi)&=\int_0^u (u-s)\,g_{\xi+sA}(A)\,ds,&
 g_\zeta(A)&\coloneqq \int_0^\infty\tr[A(\zeta+t\1)^{-1}A(\zeta+t\1)^{-1}]\,dt .
 \label{eq:bkm}
\end{align}
Indeed, the value and first derivative vanish at zero. Differentiating the resolvent representation of $\ln(\xi+sA)$ gives the stated second derivative. Continuity handles singular endpoints. If $\zeta\ge c\xi$ for $c>0$, then $g_\zeta(A)\le g_\xi(A)/c$~\cite{GaoRouze2022}. For the proof, write $G \coloneqq (\zeta+t\1)^{-1}\le F \coloneqq (c\xi+t\1)^{-1}$. Vectorizing $A$ and using $G^{\mathsf T}\otimes G\le F^{\mathsf T}\otimes F$ bounds the integrand. Substitute $t=cv$ in the integral. Since $\xi+s\Delta\ge(1-s)\xi$,
\begin{align}
 (\ln 2)\Rel(\xi+p\Delta\Vert\xi)&\le a(p)g_\xi(\Delta),&
 a(p)&=\int_0^p\frac{p-s}{1-s}\,ds=p+(1-p)\ln(1-p).
 \label{eq:upper}
\end{align}

To obtain the six signals, we dephase $E_B$ in the output $\sigma$ for the maximally entangled input. Dephasing the noisy output instead would attenuate the correlations by $p$. Let $P_i$ be the Pauli matrices and $Q_{ib} \coloneqq (\1+bP_i)/2$ for $b=\pm1$. Dephasing in basis $i$ preserves $\xi$ and retains only $\Delta_i \coloneqq \cM(P_i^{\mathsf T})\otimes P_i/4$ in $\Delta=\sum_i\Delta_i$. The two outcomes are equiprobable, so
\begin{align}
 \xi+\Delta_i&=\tfrac12\sum_{b=\pm1}\cM(Q_{ib}^{\mathsf T})\otimes Q_{ib},&
 \Rel(\xi+\Delta_i\Vert\xi)&=\Ent(\nu)-\tfrac12\sum_{b=\pm1}\Ent(\cM(Q_{ib}^{\mathsf T})).
 \label{eq:axis}
\end{align}
Since the resolvent of $\xi$ acts trivially on $E_B$, Pauli orthogonality gives $g_\xi(\Delta)=\sum_i g_\xi(\Delta_i)$. To bound each term, fix $t>0$ and put $Z \coloneqq (\xi+t\1)^{-1/2}\Delta_i(\xi+t\1)^{-1/2}$. It has a Pauli factor, so its nonzero eigenvalues occur in opposite pairs. The integrand of $g_{\xi+s\Delta_i}(\Delta_i)$ is
\begin{align}
 \tr[Z^2(\1+sZ)^{-2}]
 =\sum_{\lambda>0}\lambda^2\left[(1+s\lambda)^{-2}+(1-s\lambda)^{-2}\right]\ge\tr Z^2 .
 \label{eq:pairs}
\end{align}
Here the sum counts multiplicities. Both denominators before squaring are positive, so convexity of $x^{-2}$ applies. Integrating first in $t$ and then in $s$ gives $(\ln 2)\Rel(\xi+\Delta_i\Vert\xi)\ge g_\xi(\Delta_i)/2$. It follows that
\begin{align}
 \Rel(\xi+p\Delta\Vert\xi)\le\frac{g_\xi(\Delta)}{6\ln 2}
 \le\tfrac13\sum_{i=1}^3\Rel(\xi+\Delta_i\Vert\xi)\qquad\text{if }a(p)\le1/6 .
 \label{eq:sandwich}
\end{align}
Transposition permutes the six states. Substituting Eq.~\eqref{eq:axis} proves the comparison whenever $a(p)\le1/6$. In particular, $a(1/2)=(1-\ln2)/2<1/6$ gives Eq.~\eqref{eq:six}.

\textit{Higher dimensions.} We now average over all bases. For $d\ge3$, take $\pi$ and $\ket{\Phi}$ to be $\1/d$ and the normalized maximally entangled vector of Schmidt rank $d$. At $p=1/d$ the input overlap with $\dm{\Phi}$ is $1/d+(1-1/d)/d^2$, above the separable bound $1/d$. Let $\Delta_U$ denote $\Delta$ dephased on $E_B$ in a Haar random basis. The $d$ positive diagonal blocks of $\xi+\Delta_U$ sum to $\nu$, so $\xi+\Delta_U\le d\xi$. Hence $\xi+s\Delta_U\le[1+(d-1)s]\xi$. Applying the comparison of quadratic forms preceding Eq.~\eqref{eq:upper} with the operators interchanged gives
\begin{align}
 (\ln 2)\Rel(\xi+\Delta_U\Vert\xi)
 \ge g_\xi(\Delta_U)\int_0^1\frac{1-s}{1+(d-1)s}\,ds
 \ge\frac{3g_\xi(\Delta_U)}{2(d+2)}.
 \label{eq:haar}
\end{align}
The last step is Jensen's inequality with density $2(1-s)$. The Haar second moment $(\1+\mathrm{SWAP})/[d(d+1)]$ gives mean dephasing $T\mapsto(T+\tr(T)\1)/(d+1)$. Hence $\mathbb E\Delta_U=\Delta/(d+1)$ since $\tr_{E_B}\Delta=0$. Dephasing is an orthogonal projection commuting with the resolvents of $\xi$, so $\mathbb E g_\xi(\Delta_U)=g_\xi(\Delta)/(d+1)$. Finally,
\begin{align}
 a(1/d)\le\frac{1+1/[3(d-1)]}{2d^2}\le\frac{3}{2(d+1)(d+2)}
 \label{eq:haarcoeff}
\end{align}
by substituting $s=v/d$ in Eq.~\eqref{eq:upper} and using $(1-v/d)^{-1}\le1+v/(d-1)$. Thus some basis gives at least the noisy pair's mutual information. Its conjugate vectors with equal weights satisfy Eq.~\eqref{eq:replace} with $\epsilon=0$.

\section{The sharp Pauli comparison}\label{app:threshold}

We prove that the unique zero $p_*$ of $\delta_-(p)$ is the exact threshold for noisy singlets [Eq.~\eqref{eq:window}]. The depolarizing test in Eq.~\eqref{eq:wernergap} certifies a gain for $p>p_*$. It remains to show that no test has a positive entropy deficit for $0\le p\le p_*$.

We return to the qubit notation of Appendix~\ref{app:six} and sharpen Eq.~\eqref{eq:sandwich} by retaining the signs of the eigenvalues in Eq.~\eqref{eq:bkm}. By Eq.~\eqref{eq:axis}, the excess of the pair's mutual information over the Holevo information of the six signals, in nats, is
\begin{align}
 L_p\coloneqq(\ln 2)\left[\Rel(\xi+p\Delta\Vert\xi)-\tfrac13\sum_{j=1}^3\Rel(\xi+\Delta_j\Vert\xi)\right].
 \label{eq:excess}
\end{align}
Thus $L_p\le0$ implies Eq.~\eqref{eq:six} with $\rho_p$ in place of $\rho_{1/2}$. We bound $L_p$ for $1/2\le p\le1/\sqrt3$, an interval containing $p_*$.

\textit{Resolvents.} For $t>0$, put $A_t=(\xi+t\1)^{-1/2}\Delta(\xi+t\1)^{-1/2}=\sum_j a_j(t)\otimes P_j$ and $r_p(x)=px-\ln(1+px)$. Integrating Eq.~\eqref{eq:bkm} first in $s$ gives
\begin{align}
 (\ln 2)\Rel(\xi+p\Delta\Vert\xi)=\int_0^\infty\tr r_p(A_t)\,dt.
 \label{eq:resolvent}
\end{align}
Indeed the integrand before integration in $s$ is $(p-s)\tr[A_t^2(\1+sA_t)^{-2}]\ge0$. The same identity applies to $\Delta_j$ with $A_t$ replaced by $a_j(t)\otimes P_j$, including $p=1$ by continuity and monotone convergence.

\textit{Spectral comparison.} Suppress $t$. Let $-\alpha_i$ and $\beta_i$ be the negative and positive eigenvalues of $A$, ordered by decreasing magnitude. Pad lists by zeros. Since $\xi+\Delta\ge0$, $\alpha_i<1$. Both $\xi\pm\Delta_j$ are positive by Pauli conjugation, so $\norm{a_j}_\infty<1$. Put $T=\sum_j a_j^2=\tr_{E_B} A^2/2$. For decreasing prefix sums we claim
\begin{align}
 (\beta_i)_i\succeq(\alpha_i/3,\alpha_i/3,\alpha_i/3)_i,\qquad
 \lambda(T)\succeq_w(\alpha_i^2/3,\alpha_i^2/3)_i .
 \label{eq:prefix}
\end{align}
Here $\succeq_w$ means domination of every prefix sum, and $\succeq$ also requires equal totals.

Let $F_k$ project onto the span of the $B$ Schmidt vectors of the first $k$ negative eigenvectors. The compression $C_k$ of $A$ to $F_k\otimes\1$ has dimension at most $4k$ and trace zero since $\tr_{E_B}A=0$. It retains the selected negative eigenvalues. Its at most $3k$ positive eigenvalues therefore sum to at least $\sum_{i\le k}\alpha_i$. The variational principle gives the first comparison at multiples of three. Concavity of prefix sums fills the gaps, and $\tr A=0$ gives equal totals. Since the $F_k$ are nested, the same prefix bounds for $j\le k$ hold inside $C_k$. Thus its positive eigenvalues weakly majorize the first $k$ triples. Adding their squared sum to the contribution of the retained negative eigenvalues gives $\tr C_k^2\ge(4/3)\sum_{i\le k}\alpha_i^2$. Now $\sum_{i\le2k}\lambda_i(T)\ge\tr(F_kT)\ge\tr C_k^2/2$. The last inequality follows by dropping the squared norm of the off-diagonal block. Interpolation at odd indices proves the second comparison.
We use here that weak majorization increases sums of increasing convex functions vanishing at zero. For $(x-z)_+$ this follows from $\sum_i(x_i-z)_+=\max_k(\sum_{i\le k}x_i-kz)$ for decreasing $x_i$, including the empty prefix. Piecewise linear approximation gives the general case.

Set $c=\tr A^2-(4/3)\sum_i\alpha_i^2\ge0$ and $\ell(u)=-\ln(1-u/3)$. Apply Eq.~\eqref{eq:prefix} to the concave function $r_p(x)-p^2x^2/2$ on $x\ge0$ and the increasing convex function $\ell(u)-u/3$ on $0\le u<3$. This gives
\begin{align}
 \tr r_p(A)&\le\sum_i[r_p(-\alpha_i)+3r_p(\alpha_i/3)]+p^2c/2,\notag\\
 \tfrac13\sum_j\tr r_1(a_j\otimes P_j)
 &=-\tfrac13\sum_j\tr\ln(\1-a_j^2)\ge\tr\ell(T)\ge2\sum_i\ell(\alpha_i^2/3)+c/6.
 \label{eq:spectral}
\end{align}
For the middle inequality apply Jensen's inequality in each eigenvector of $T$, first to the spectral measures of $a_j^2$ and then to the average over $j$. The last step uses $\tr T=\tr A^2/2$.

\textit{Integrating the negative eigenvalues.} For $1/2\le p\le1/\sqrt3$ the coefficient $p^2/2-1/6$ is nonpositive. Subtracting in Eq.~\eqref{eq:spectral} gives $L_p\le\int_0^\infty\sum_i f_p(\alpha_i(t))\,dt$ with
\begin{align}
 f_p(x)=r_p(-x)+3r_p(x/3)-2\ell(x^2/3).
\end{align}
For $n\ge3$ the coefficient of $x^n$ in $nf_p(x)$ is $p^n(1-3^{1-n})$ for odd $n$ and $p^n(1+3^{1-n})-4/3^n$ for even $n$. Both are nonnegative since $(3/2)^4>4$.

Put $J(x)=\tr(-\Delta-x\xi)_+$, where the subscript denotes the positive part. For $x>0$, congruence identifies the number of $\alpha_i(t)>x$ with the positive inertia of $-\Delta-x\xi-xt\1$. Integrating this count over $t$ gives $J(x)/x$. Hence
\begin{align}
 I_n\coloneqq\int_0^\infty\sum_i\alpha_i(t)^n\,dt
 =n\int_0^1 x^{n-2}J(x)\,dx\le\frac{I_2}{n-1}\qquad(n\ge2).
 \label{eq:moment}
\end{align}
Indeed $J$ is convex as a supremum of affine functions and $J(1)=0$. Thus $J(x)/(1-x)$ is nonincreasing. Its covariance with $x^{n-2}$ under the density $2(1-x)$ is nonpositive, proving the bound.

The quadratic term uses equality in Eq.~\eqref{eq:moment}. Bound the higher terms separately and sum the convergent series using $\varphi(u)=(1+u)\ln(1+u)-u=\sum_{n\ge2}(-u)^n/[n(n-1)]$. Using $2\ell(x^2/3)=2[r_1(x/3)+r_1(-x/3)]$ and integrating $c\ge0$ gives
\begin{align}
 L_p&\le I_2\big\{\varphi(-p)+3\varphi(p/3)-2[\varphi(1/3)+\varphi(-1/3)]\big\}
 =4I_2(\ln2)\,\delta_-(p),\qquad I_2\le\tfrac34g_\xi(\Delta).
 \label{eq:sharpcomparison}
\end{align}
Equation~\eqref{eq:wernergap} gives $\delta_-'(p)=\tfrac14\log_2[(3+p)/(3(1-p))]>0$ for $0<p<1$. The signs at $0.53767265154$ and $0.53767265155$ are negative and positive, respectively. To verify them with rational arithmetic, use $\ln x=2\sum_{k=0}^{99}z^{2k+1}/(2k+1)+R$ for each logarithm in $(\ln2)\delta_-(p)$, where $z=(x-1)/(x+1)$ and $|R|\le2|z|^{201}/[201(1-z^2)]$.

Thus $1/2<p_*<1/\sqrt3$ and Eq.~\eqref{eq:sharpcomparison} gives $L_{p_*}\le0$ at the exact root. Convexity of relative entropy and its minimum at $p=0$ give $L_p\le0$ for all $p\le p_*$. The six signals therefore have average output entropy at most the conditional entropy of the pair. The minimum output entropy is at most this average, proving the converse in Eq.~\eqref{eq:window}.

\section{PPT certificate and finite communication advantage}\label{app:ppt}

For Theorem~\ref{thm:ppt}, direct expansion verifies $\sum_j q_j^2=s^2-f$ for the choice
\begin{align}
 (q_1,q_2,q_3,q_4,q_5) \coloneqq
 \left(a^2+\frac{b^2+c^2}{2}+\frac{24z^2}{25},\
 \sqrt3\left(\frac{b^2-c^2}{2}+\frac{4z^2}{25}\right),\
 \sqrt2(bc+az/5),\ \sqrt{14}\,bz/5,\ \sqrt{38}\,cz/5\right).
 \label{eq:forms}
\end{align}
For distinct $u,v\in\{a,b,c\}$, define $\ell$ by the moments below~\cite{Henrion2025} and set all others to zero.
\begingroup
\setlength{\arraycolsep}{8pt}
\renewcommand{\arraystretch}{1.6}
\begin{align}
 \begin{array}{c|*{9}{c}}
 \boldsymbol{h} & \boldsymbol{u^6} & \boldsymbol{u^4v^2} & \boldsymbol{a^2b^2c^2}
 & \boldsymbol{u^4z^2} & \boldsymbol{u^2v^2z^2} & \boldsymbol{u^2z^4}
 & \boldsymbol{z^6} & \boldsymbol{u^2abcz} & \boldsymbol{abcz^3}\\ \hline
 \boldsymbol{\ell(h)} & 4000 & 3 & 2 & 600 & 19 & 1500 & 21000 & 3 & 162
 \end{array}.
 \label{eq:table}
\end{align}
\endgroup
Then $\ell(sa^2b^2)=27$, $\ell(sf)=3\cdot27+25500/625-4(9+162)/5=-15$, and $\ell(s^3)=52308$. Order the cubic monomials $h_i$ as $(a^3,ab^2,ac^2,az^2,bcz)$, its two cyclic shifts in $a,b,c$, then $(z^3,za^2,zb^2,zc^2,abc)$. This gives $[\ell(h_i h_j)]=G_1^{\oplus3}\oplus G_2$, where
\begin{align}
 G_1&\coloneqq \begin{pmatrix}
 4000&3&3&600&3\\3&3&2&19&3\\3&2&3&19&3\\600&19&19&1500&162\\3&3&3&162&19
 \end{pmatrix},&
 G_2&\coloneqq \begin{pmatrix}
 21000&1500&1500&1500&162\\1500&600&19&19&3\\1500&19&600&19&3\\1500&19&19&600&3\\162&3&3&3&2
 \end{pmatrix}.
 \label{eq:gram}
\end{align}
The ordered lists of leading principal minors are
\begin{align}
 D(G_1)&=(4000,11991,19982,25421800,3827182),\label{eq:minora}\\
 D(G_2)&=(21000,10350000,4937919000,2244105528000,121295119008).\label{eq:minorb}
\end{align}
Hence $\ell(h^2)>0$ for every nonzero real homogeneous cubic $h$. Since the entries of $y$ are linearly independent, $Z v^{\mathsf T}\beta v=\sum_i\ell((x_i v^{\mathsf T}y)^2)>0$ for real $v\ne0$, justifying the inverse in Eq.~\eqref{eq:q}.

\textit{Entanglement witness.} With $\Pi \coloneqq \1_{E_B}-\dm0$ and $V_j \coloneqq \ketbra0j+\ketbra j0$, define
\begin{align}
 W \coloneqq {}&\1_{E_A}\otimes(\dm0+\eta^{-2}\Pi)
 -\eta^{-1}\sum_j F_j\otimes V_j .
 \label{eq:witness}
\end{align}
For every state $\tau$ and unit vector $v$, Eq.~\eqref{eq:unitball} and Cauchy--Schwarz give $\tr[W(\tau\otimes\dm v)]\ge(|v_0|-\eta^{-1}\norm{\Pi v}_2)^2$. Thus $W$ has nonnegative expectation on every separable state. For $\rho$ in Eq.~\eqref{eq:pptstate}, we obtain $\tr(W\rho)=\ell(sf)/Z=-15/Z<0$.

\textit{From spectra to rates.} By Eqs.~\eqref{eq:exactC} and~\eqref{eq:sign}, the uniform sign code achieves $C(\cN_t)+\Delta_t$ bits per use, where $\Delta_t\coloneqq\Ent_{\min}(\cM_t)-\Ent(B|E_B)_{\omega_t}$. For $X\coloneqq[X_1\ \cdots\ X_5]$, summing over the ten outcomes gives $\omega_t$ with Schur complement $tS$,
\begin{align}
 \omega_t&=\begin{pmatrix}
 (1-t)\beta&\sqrt{t(1-t)}X/5\\
 \sqrt{t(1-t)}X^\dagger/5&t\1_5\otimes\beta/5
 \end{pmatrix},&
 S&\coloneqq \frac{\1_5\otimes\beta}{5}-\frac{X^\dagger\beta^{-1}X}{25}.
 \label{eq:matrix}
\end{align}
Without assistance, replace $\beta$ by $1$ and $X_j$ by $u_j\coloneqq\tr(F_j\tau)$. Rotating $u$ onto one axis gives four eigenvalues $t/5$ and two, $\lambda_\pm$, with sum $1-4t/5$ and product $t(1-t)(5-\norm{u}_2^2)/25$. Their entropy decreases as they separate. The first basis vector attains $\norm{u}_2=1$, the maximum in Eq.~\eqref{eq:unitball}, so $4t(1-t)/25\le\lambda_-\le t/5$ at the minimum. The five small terms give $\Ent_{\min}(\cM_t)\ge(24/25)L_t-t$ since $L_t\le1$.

With assistance, put $J\coloneqq\beta^{-1/2}XX^\dagger\beta^{-1/2}/25$ and $q\coloneqq\tr J=Q_F(\rho)/25$, so $\tr S=1-q$. Reversing the factors preserves the spectrum of $\omega_t$ and reveals the weight of the small block,
\begin{align}
 V&\coloneqq \begin{pmatrix}\sqrt{1-t}\,\beta^{1/2}&0\\ \sqrt{t}\,X^\dagger\beta^{-1/2}/5&\sqrt{tS}\end{pmatrix},&
 VV^\dagger&=\omega_t,&
 V^\dagger V&=\begin{pmatrix}(1-t)\beta+tJ&*\\ *&tS\end{pmatrix}.
 \label{eq:factor}
\end{align}
For $\gamma\coloneqq(\beta\oplus t\1_{30}/30)/(1+t)$, positivity of relative entropy gives $\Ent(\omega_t)\le-\tr(V^\dagger V\log_2\gamma)$. Only the diagonal blocks contribute. Subtracting $\Ent(\beta)$ and writing $\lambda\coloneqq\lambda_{\min}(\beta)$ gives
\begin{align}
 \Ent(B|E_B)_{\omega_t}&\le t(1-q)\log_2(30/t)-t\tr(J\log_2 \beta)-t\Ent(\beta)+\log_2(1+t)
 \le (1-q)L_t+t\log_2(30e/\lambda).
 \label{eq:assist}
\end{align}
As $\Ent(\mu_t)=L_t+O(t)$, these bounds prove Eqs.~\eqref{eq:asymC} and~\eqref{eq:asymA}. Direct inversion gives $\lambda^{-1}\le\tr\beta^{-1}<2^{22}$, so $\log_2(30e/\lambda)<29$. With $m\coloneqq\log_2(1/t)$ and $Q_F(\rho)>1+1/6000$ from Eq.~\eqref{eq:qbound}, we obtain
\begin{align}
 C_\rho(\cN_t)-C(\cN_t)\ge\Delta_t>t\left(m/150000-30\right)\ge10t
 \qquad(0<t\le2^{-6\,000\,000}).
 \label{eq:finite}
\end{align}

\textit{A larger parameter range.} We now estimate the terms linear in $t$ using the full matrices. For $m\ge16\,384$, put $\alpha\coloneqq1-2^{-40}$, $\kappa\coloneqq4\alpha/25$, and $r\coloneqq4/5+\kappa$. Then $\kappa t\le\lambda_-\le t/5$, $\lambda_+\ge1-t\ge\alpha$, and $1-\lambda_+\ge rt$. Since $-x\log_2 x$ increases up to $1/e$ and $-\ln\lambda_+\ge1-\lambda_+$,
\begin{align}
 \Ent_{\min}(\cM_t)/t\ge rm+c_-,\qquad
 c_-\coloneqq\tfrac45\log_2 5+\kappa\log_2(25/4)+\alpha r/\ln2>3.66554 .
 \label{eq:sharplower}
\end{align}
For positive $Y$, write $h(Y)\coloneqq-\tr(Y\log_2Y)$. Pinching the two blocks in Eq.~\eqref{eq:factor} bounds $\Ent(\omega_t)$ above by $h(\beta+t(J-\beta))+h(tS)$. Bound the first term by the tangent to $h$ at $\beta$ and use $h(tS)/t=(1-q)m+h(S)$. Discard $-t\Ent(\beta)$ and dephase $S$ to obtain
\begin{align}
 \Ent(B|E_B)_{\omega_t}/t\le(1-q)m+c_+,\qquad
 c_+\coloneqq(1-q)/\ln2-\tr(J\log_2\beta)+h(\operatorname{diag} S)<3.84434 .
 \label{eq:sharpupper}
\end{align}
The rational diagonal of $S$ gives $h(\operatorname{diag} S)<2.284762$. We bound $-\tr(J\log_2\beta)$ in two ways. Resolving $\beta$ into its six spectral projections $P_i$ gives $\sum_i\tr(XX^\dagger P_i)\log_2(1/\lambda_i)/(25\lambda_i)<0.174390$, where $\lambda_i$ are its eigenvalues. Alternatively, integrate the convex function $g(z)\coloneqq\tr[J(\1-\beta)(\beta+z(\1-\beta))^{-1}]$ from zero to one and divide by $\ln2$. Use $g(0)\le q\,2^{22}$ up to $2^{-40}$ and eight equal trapezoids on each $[2^{-k},2^{1-k}]$, $1\le k\le40$, to get an upper bound of $0.174603$. Evaluating the full trace in Eq.~\eqref{eq:q} gives $r-1+q>0.00001134117$. Hence
\begin{align}
 C_\rho(\cN_t)-C(\cN_t)\ge\Delta_t>t(0.00001134117\,m-0.17880)>0.007t
 \qquad (0<t\le2^{-16\,384}).
 \label{eq:uniformgain}
\end{align}

\textit{Direct spectral check.} At $t=2^{-16\,384}$ we evaluate $\Delta_t$ from Eq.~\eqref{eq:matrix} without a small-$t$ expansion. Put $D\coloneqq\operatorname{diag}(1,1,\sqrt3,\sqrt2,\sqrt{14},\sqrt{38})$ and $E\coloneqq\operatorname{diag}(\sqrt{1-t},\sqrt t,\sqrt{3t},\sqrt{2t},\sqrt{14t},\sqrt{38t})\otimes D$. The matrices $D^{-1}\beta D$ and $E^{-1}\omega_t E$ are rational and split into blocks of sizes $(3,1,1,1)$ and $(12,8,8,8)$. After clearing denominators, we use exact sign changes of each characteristic polynomial to isolate all its roots in disjoint intervals of width at most $6t/2^{125}$. We isolate $\lambda_\pm$ at $\norm{u}_2=1$ in the same way.

To avoid cancellation, pair each large root with its value at $t=0$ and bound the entropy difference by the mean value theorem using $h'(x)=-\log_2 x-1/\ln2$. For each small root $tx$ use $h(tx)/t=x(m-\log_2 x)$. After removing powers of two, evaluate $\ln y$ for $1\le y\le2$ by the first 40 terms of $2\operatorname{arctanh}z$, $z\coloneqq(y-1)/(y+1)$. The tail is at most $2z^{81}/[81(1-z^2)]$. Outward rational bounds give
\begin{align}
 0.00908007140021<\Delta_t/t<0.00908007140022\qquad(t=2^{-16\,384}).
 \label{eq:directgain}
\end{align}

\end{document}